\documentclass[10pt,aps,prd,nofootinbib,showpacs,superscriptaddress,twocolumn,floatfix]{revtex4-1}
\usepackage{amsmath,amssymb}
\usepackage[utf8]{inputenc}
\usepackage{graphicx}
\usepackage{mathrsfs}
\usepackage{bm}
\usepackage{bbm}
\usepackage{indentfirst}
\usepackage{epstopdf}
\usepackage{color}
\usepackage{xcolor}
\usepackage{hyperref}
\usepackage{booktabs}
\usepackage{braket}
\usepackage{placeins}
\usepackage{multirow}
\usepackage{slashed}
\usepackage{physics}
\usepackage{tabularx}
\newcommand{\chidof}{\chi^2/\text{d.o.f.}}
\newcommand{\TCEP}{T^{\rm CEP}_c}
\newcommand{\muCEP}{\mu_{B,c}^{\rm CEP}}
\newcommand{\Nconf}{N_{\rm conf}}
\newcommand{\nth}{{}^{\rm th}} %

\hypersetup{
    colorlinks=true,     %
    linkcolor=blue,      %
    citecolor=blue,      %
    filecolor=blue,      %
    urlcolor=blue,       %
    linktoc=page
}

\begin{document}
\title{QCD equation of state and search for a critical endpoint at T=108 MeV}

\author{D. A. Clarke}
\affiliation{Fakult\"at f\"ur Physik, Universit\"at Bielefeld, D-33615 Bielefeld, Germany}

\author{H.-T. Ding}
\affiliation{Key Laboratory of Quark and Lepton Physics (MOE) and Institute of
Particle Physics, Central China Normal University, Wuhan 430079, China}

\author{J.-B. Gu}
\affiliation{INFN Sezione di Pisa,
	Largo Pontecorvo 3, I-56127 Pisa, Italy}

\author{S.-T. Li}
\affiliation{Key Laboratory of Quark and Lepton Physics (MOE) and Institute of
Particle Physics, Central China Normal University, Wuhan 430079, China}

\author{Swagato Mukherjee}
\affiliation{Physics Division, Brookhaven National Laboratory, Upton, New York 11973, USA}

\author{P. Petreczky}
\affiliation{Physics Division, Brookhaven National Laboratory, Upton, New York 11973, USA}

\author{C. Schmidt}
\affiliation{Fakult\"at f\"ur Physik, Universit\"at Bielefeld, D-33615 Bielefeld, Germany}

\author{H.-T. Shu}
\affiliation{Key Laboratory of Quark and Lepton Physics (MOE) and Institute of
Particle Physics, Central China Normal University, Wuhan 430079, China}

\author{K.-F. Ye}
\affiliation{Key Laboratory of Quark and Lepton Physics (MOE) and Institute of
Particle Physics, Central China Normal University, Wuhan 430079, China}

\begin{abstract}
We calculate net baryon number susceptibilities through fourth order in $(2+1)$-flavor lattice QCD at $T\simeq108$ MeV using HISQ ensembles with physical quark masses and a fixed lattice spacing $a \approx 0.18$~fm. The simulations cover 24 values of the imaginary baryon chemical potential in the range $0\leq\operatorname{Im}(\mu_B/T)\leq\pi$. We analyze the data using ansätze motivated by the hadron resonance gas and multi-point Padé approximants. Within the two-term hadronic parametrization, the fitted coefficient of the second fugacity term is consistent with zero. The Padé pole structures resemble those obtained from analytic hadron resonance gas mock data and do not provide an unambiguous signal of a critical endpoint within the sensitivity of the present analysis. Analytic continuation of the fitted hadronic ansätze yields estimates for the pressure difference, net baryon number density, and baryon number susceptibility at real chemical potentials up to $\mu_B\simeq800$ MeV, with uncertainties increasing substantially at large chemical potential.

\end{abstract}

\maketitle

\section{Introduction}
\label{sec:intro}

Determining the existence and precise location of the critical endpoint (CEP) in the QCD phase diagram remains one of the outstanding challenges in contemporary high-energy nuclear physics. Locating this critical endpoint is essential not only for fundamental understanding of QCD matter but also for guiding experimental searches in heavy-ion collisions conducted at RHIC (BES-II), FAIR,  NICA and CEE~\cite{Galatyuk:2019lcf,Lu:2016htm,Stephanov:2024xkn,Chen:2024aom}. 

Although the chiral phase transition temperature of QCD in the chiral limit (vanishing up- and down-quark masses)—approximately 135 MeV \cite{HotQCD:2019xnw,Kotov:2021rah} at zero baryon density—naturally sets an upper bound for the critical temperature of the CEP~\cite{Karsch:2019mbv,Ding:2024sux}, direct first-principles lattice QCD studies at real baryon chemical potential are severely limited by the fermion sign problem. Consequently, numerous indirect lattice approaches have been developed, including Taylor expansions around $\mu_B=0$, imaginary chemical potential methods combined with analytic continuation, the study of Lee-Yang edge singularities, and density-of-states resummation based on the
Polyakov-loop constraint effective potential~\cite{deForcrand:2002hgr,DElia:2002tig,Stephanov:2006dn,Allton:2003vx,Gavai:2003mf,Bollweg:2022fqq,Dimopoulos:2021vrk,Mukherjee:2021tyg,Mondal:2021jxk,Borsanyi:2021sxv,Mukherjee:2019eou,Ding:2026fgp,Borsanyi:2026mel}. Importantly, lattice QCD studies using these methods find no evidence for a CEP at temperatures above approximately 135 MeV, confirming this theoretical expectation~\cite{Bollweg:2022fqq,Borsanyi:2024xrx,Borsanyi:2026mel}.

Several lattice QCD studies point to a possible CEP at temperatures lower than 135 MeV. The Bielefeld-Parma collaboration, using simulations at imaginary chemical potentials at $T\gtrsim 120$ MeV and multi-point Padé approximants to search for Lee-Yang edge singularities, suggests the possibility of critical behavior emerging at
$\TCEP=102^{+11}_{-23}$ MeV 
and 
$\muCEP=428^{+162}_{-74}$ MeV~\cite{Clarke:2024ugt}.
Similarly, 
an analysis that uses lattice QCD data at $T \gtrsim 125$ MeV from the Wuppertal-Budapest collaboration, applying the method of contours of constant entropy density, suggests 
$\TCEP = 114.3\pm 6.9$ MeV and $\muCEP = 602.1 \pm62.1$ MeV~\cite{Shah:2024img}. A complementary lattice analysis using an improved equation of
state excludes a CEP at $\mu_B<450$~MeV at the $2\sigma$ level
under strangeness neutrality~\cite{Borsanyi:2025dyp}.
Predictions from other theoretical frameworks, including functional renormalization group~\cite{Fu:2019hdw}, Dyson-Schwinger equations~\cite{Gunkel:2021oya}, holographic approaches motivated by AdS/CFT correspondence~\cite{Hippert:2023bel}, Padé resummations probing Lee-Yang edge singularities~\cite{Basar:2023nkp}, and constraints from neutron-star observations~\cite{Ecker:2025vnb}, also suggest a similar low-temperature ($\sim 110$ MeV) and high-density region for the CEP. However, a recent study by the Wuppertal–Budapest collaboration, based on imaginary-$\mu_B$ simulations for $T \gtrsim 130\,\mathrm{MeV}$ and detailed uncertainty analysis of Lee–Yang–zero extrapolations, arrives at a similar
$\TCEP \lesssim 103\,\mathrm{MeV}$,
but notably allows for the possibility that the CEP may not exist~\cite{Adam:2025phc}. More recently, a density-of-states study by the same collaboration
reports hints of criticality near $T=96$~MeV at a single lattice
spacing, with systematic effects still to be
controlled~\cite{Borsanyi:2026mel}.

Experimentally, measurements of fluctuation observables generally find no indication of critical behavior for $\sqrt{s_{NN}} < 3$ GeV or for $\sqrt{s_{NN}} \geq 7.7$ GeV
~\cite{HADES:2020wpc,STAR:2021fge,STAR:2022etb}. BES-II reports a 2-5$\sigma$
deviation from non-critical baselines near 19.6 GeV, but its interpretation
remains baseline-dependent~\cite{STAR:2025zdq}.
Mapping these energies onto chemical freeze-out parameters confines any putative CEP to the temperature range $T \simeq 80\text{–}135$ MeV~\cite{Lysenko:2024hqp}. While this defines the search region, direct lattice QCD simulations there face profound technical challenges. The primary obstacle is the exponential deterioration of the signal-to-noise ratio for baryon number fluctuations, a direct consequence of the Boltzmann suppression of baryonic states at low temperature. This effect becomes increasingly severe as the temperature is lowered, demanding immense computational resources to achieve the statistical precision required for a reliable search for criticality. Consequently, present lattice studies are largely limited to indirect probes of this region through extrapolations from simulations at $T\gtrsim 120$ MeV, a gap which limits the reliability of current CEP estimates.

In this work, we address precisely this critical gap by conducting the first comprehensive lattice QCD investigation performed \emph{directly} at a low temperature of $T\approx108$ MeV with nonzero imaginary chemical potential. 
Utilizing ($2{+}1$)-flavor HISQ ensembles at the physical pion mass
at 24 densely spaced values of imaginary baryon chemical potential, with $\mu_B/T$ ranging from 0 to $i\pi$, we compute baryon-number fluctuations up to fourth order. Our data are analyzed with both physically motivated Ansätze and multi-point Padé approximants, and are qualitatively compared with predictions from the hadron resonance gas model (HRG), which provides the natural benchmark for smooth, analytic hadronic thermodynamics at this temperature. 
This approach allows us to search for signatures of Lee--Yang
edge singularities and to estimate thermodynamic observables
at real $\mu_B$ through analytic continuation.
These results provide a low-temperature lattice benchmark for
further studies of the QCD equation of state and the search
for a critical endpoint.

\section{Methodology}
\label{sec:method}

To investigate the presence of a CEP at low temperature, we analyze lattice QCD results for baryon number susceptibilities $\chi_n^B$ at imaginary baryon chemical potential $\hat{\mu}_B = \mu_B/T$. 
Our strategy employs a two-pronged approach to systematically test the thermodynamic behavior of QCD matter at $T \approx 108$ MeV, 
utilizing both parametric Ans\"atze and a non-parametric method.

First, we consider physically motivated parametric Ans\"atze for the pressure that assume hadron-like thermodynamics and analyticity in the baryon chemical potential.
The first of these, 
Ansatz I,
is an ideal hadron resonance gas (HRG) model, in which all hadronic interactions are accounted for by adding hadronic resonances, 
and where the pressure $f$ can be written as:
\begin{equation}
f(\hat{\mu}_B) = A(T)\cosh(\hat{\mu}_B)\,.
\label{eq:HRG-ideal}
\end{equation}
This Ansatz serves as a benchmark for identifying interaction effects, as deviations from its predictions signal the presence of additional
non-resonance interactions. 

Next, we extend this baseline model with 
Ansatz II
to include a second-order virial coefficient $B(T)$, characterizing the leading-order baryon-baryon interactions. The resulting HRG-motivated interacting Ansatz is expressed as~\cite{Huovinen:2017ogf}
\begin{equation}
f(\hat{\mu}_B) = A(T)\cosh(\hat{\mu}_B) + B(T)\cosh(2\hat{\mu}_B)\,,
\label{eq:HRG-interacting}
\end{equation}
where the second term vanishes in the non-interacting limit, thereby clearly isolating contributions from pairwise baryon interactions. By comparing fits of this Ansatz to lattice data with those from the purely non-interacting case, we quantify the extent of baryon interactions present at the simulated temperature.

Complementing this parametric approach, we employ a non-parametric method to search directly for Lee-Yang edge singularities. This involves the use of multi-point Pad\'e approximants~\cite{Dimopoulos:2021vrk}:
\begin{equation}
{f(x)\approx\,} R^{m}_{n}(x) \equiv \frac{P_m(x)}{1 + Q_n(x)} = \frac{\sum_{i=0}^{m} a_{i} x^{i}}{1+\sum_{j=1}^{n} b_{j} x^{j}} \,,
\label{eq:pade_ansatz}
\end{equation}
where we use $x \equiv \cosh(\hat{\mu}_B)-1$ to preserve the correct parity properties of baryon number susceptibilities $\chi_n^B$~\cite{Adam:2025phc}. The coefficients $a_i$ and $b_j$ are determined by fits to lattice QCD data obtained at imaginary baryon chemical potentials. The zeros (roots of the numerator polynomial $P_m(x)$) and poles (roots of the denominator $1+Q_n(x)$) of the resulting rational function $R_{n}^{m}(x)$ in the complex $\hat{\mu}_B$ plane can be used to infer the presence of branch points and Lee-Yang-type singularities; genuine physical singularities correspond specifically to poles that are not canceled by nearby zeros. To assess the physical significance and robustness of any identified singular structures, we apply the same analysis to mock data generated from the HRG model, where statistical errors are simulated based on the signal-to-noise ratio of our lattice data. These mock data are analytic by construction and thus free of genuine critical singularities.

To test these hypotheses, we compute the baryon number susceptibilities as derivatives of the pressure,
\begin{equation}
\chi_n^B = \frac{\partial^n}{\partial \hat{\mu}_B^n} f(\hat{\mu}_B)\,,
\end{equation}
and fit the lattice data for $\chi_1^B$ through $\chi_4^B$ using the Ans\"atze described above. All fits are performed jointly across multiple values of imaginary chemical potential, with full covariance treatment of statistical uncertainties.

\section{Lattice setup}

We use the tree-level improved Symanzik gauge action and (2 + 1)-flavor highly improved staggered quarks (HISQ) on $20^3 \times 10$ lattices. We introduce the same purely imaginary chemical potential for each quark flavor, i.e., $\mu_q = \mu_u=\mu_d=\mu_s$, which corresponds to baryon chemical potential $\mu_B = 3\mu_q$. The simulations were performed at 24 values in the range $\mu_B/T \in [0,i\pi]$ at a fixed temperature of $T = 107.71~\mathrm{MeV}$. The quark masses are fixed at their physical values, with mass-degenerate light quarks $m_u=m_d$ and $m_l/m_s=1/27$, corresponding to a pion mass $M_\pi$ of 135 MeV. We measured cumulants of the net baryon number density
up to fourth order, %
\begin{equation}
\chi_n^B = \frac{N_\tau^3}{N_\sigma^3}\left(\frac{\partial}{\partial \hat{\mu}_B}\right)^{{n}}\ln Z_{QCD}\,.
\end{equation}
These quantities are also often called baryon number susceptibilities.
In general, about 800 and 300 random vectors were used to construct first- and higher-order
unbiased noisy estimators of the observables. Additionally, we perform simulations on a $32^3 \times 10$ lattice to examine finite-volume effects. The parameters and statistics are detailed in \autoref{tab:stat} of Appendix~\ref{app:lqcd_V}. In the following, the results shown are from the $20^3\times10$ lattice unless otherwise stated.

\section{Results}
\label{sec:results}
\subsection{Lattice QCD results and fits with hadron gas models}

\begin{figure}[!t]
\centering
\includegraphics[width=\columnwidth]{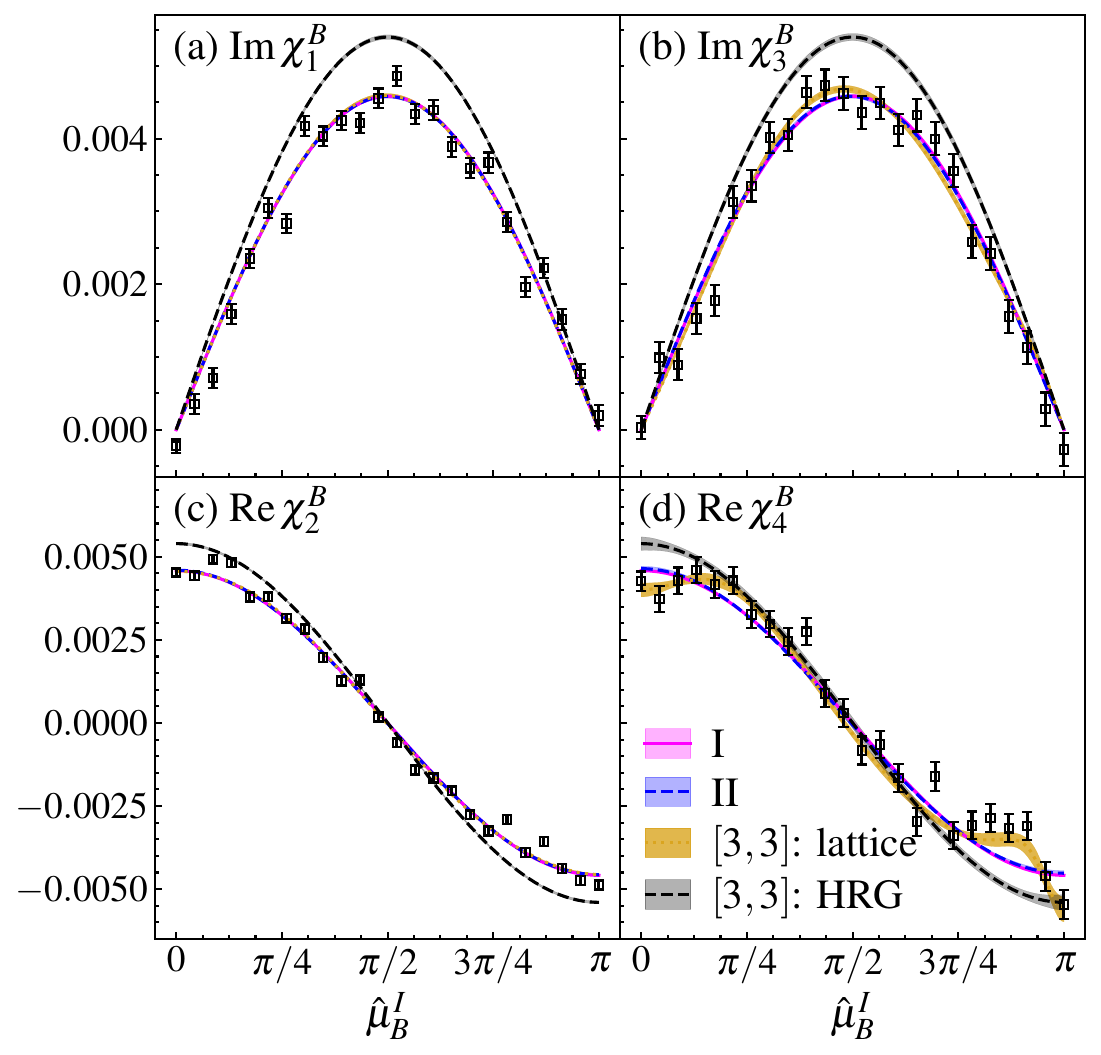}
\caption{Baryon number susceptibilities at $T\approx108$ MeV as functions of $\hat\mu_B^I$. Open squares show lattice QCD data. Magenta solid and blue dashed curves show joint fits using Ans\"atze I and II, respectively. Golden dotted and black dashed curves show multi-point Pad\'e $[3,3]$ fits to lattice QCD and HRG mock data, respectively. Curves denote bootstrap medians; bands and error bars show central 68.27\% intervals.}
\label{fig:fits_lqcddata_3a-Pade}%
\end{figure}

Our lattice results for the cumulants of the net baryon density $\chi_1^B$--$\chi_4^B$ calculated on
a $20^3\times 10$ lattice are shown in~\autoref{fig:fits_lqcddata_3a-Pade} as a function of $\hat{\mu}_B^I\equiv{\rm Im}~\hat\mu_B$.
For a subset of $\hat{\mu}_B^I$ values we performed calculations on $32^3\times 10$ lattices and found that finite-volume effects
are small as discussed in Appendix~\ref{app:lqcd_V}. 
We perform joint fits of the lattice results for $\chi_1^B$--$\chi_4^B$
with Ans\"atze I and II.
The fit results are also shown in~\autoref{fig:fits_lqcddata_3a-Pade}. Both models describe the data well, yielding statistically comparable $\chidof$ and corrected Akaike Information Criterion (AICc) values as discussed in Appendix~\ref{app:uncertainty}. 

The overall thermodynamic behavior at $T \approx 108$ MeV is well described by both non-interacting and weakly interacting hadron resonance gas scenarios. For the interacting ansatz (Ansatz II), the central value of the second-order interaction parameter $B(T)$ is about three orders of magnitude smaller than that of $A(T)$, and $B(T)$ is statistically consistent with zero. Crucially, the data show no statistically significant preference for this interacting Ansatz over the simpler non-interacting one (Ansatz I). 

For the overall normalization, we find
$A_{\mathrm{LAT}}/A_{\mathrm{HRG}}\simeq0.85$, corresponding to a
suppression of approximately $15\%$. This suppression may partly
reflect cutoff effects in the baryon spectrum. For illustration,
a common upward shift of $40$--$50$~MeV in the proton and neutron
masses, with all other HRG contributions held fixed, reduces
$A(T)$ by approximately $13$--$16\%$ at $T\simeq108$~MeV, comparable
to the observed normalization difference. The magnitude of this
illustrative shift is comparable to the approximately $35$~MeV
excess over the physical nucleon mass found on the coarsest
$(2+1+1)$-flavor HISQ ensemble ($a\simeq0.15$~fm) of
Ref.~\cite{Lin:2019pia}.

Taken together, the absence of a statistically significant preference
for Ansatz II and the possible non-critical origin of the normalization
difference motivate a complementary search for subtler, non-analytic
signatures of criticality that might remain unresolved in the fits to
smooth, analytic hadronic models. We therefore employ multi-point
Pad\'e analysis, which does not impose the hadronic functional forms
used above.

\begin{figure}[!htpb]
\centering
\includegraphics[width=0.45\textwidth]{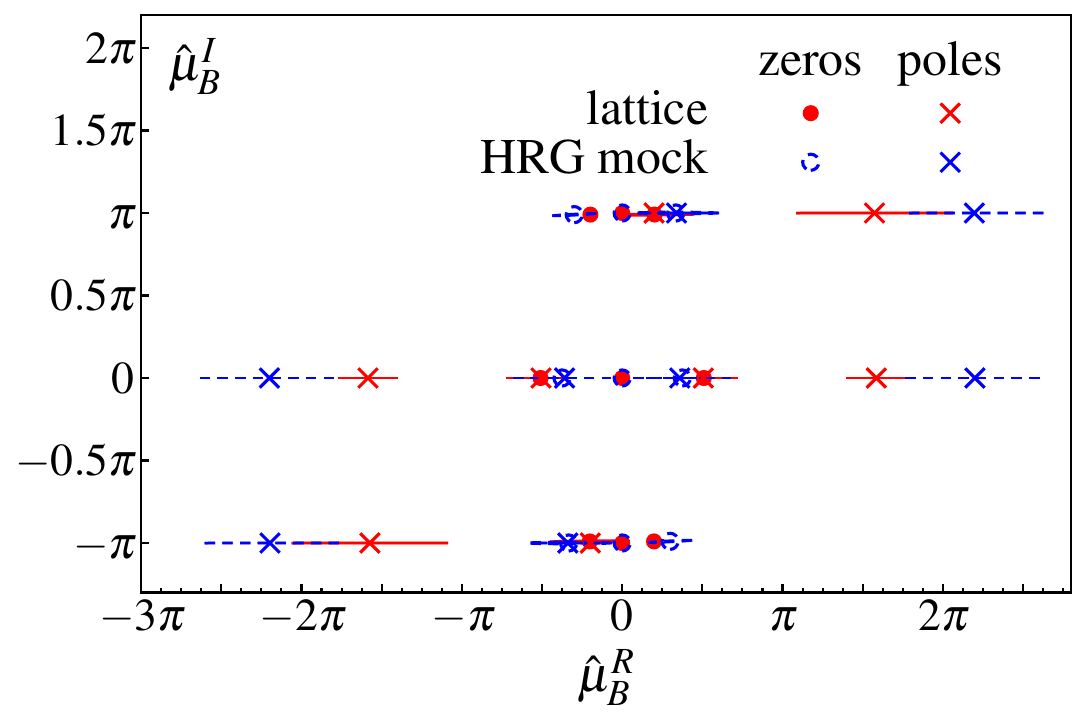}
\caption{Zeros and poles in the complex plane for %
the baryon number density $n_B$ obtained from the multi-point Padé fits to lattice QCD data and HRG mock data for $\chi_1^B$--$\chi_4^B$.}
\label{fig:RootsPoles}
\end{figure}

\subsection{Search for singularities via Pad\'e approximants}
Following Ref.~\cite{Clarke:2024ugt}, we utilize multi-point Pad\'e approximants $R^{m}_{n}(x)$ to the pressure. 
We fit its derivatives jointly to the baryon-number
cumulants.
We select the lowest-order approximant, $[3,3]$, that provides a reasonable fit to the lattice data, as shown in~\autoref{fig:fits_lqcddata_3a-Pade}. To search for signatures of Lee--Yang edge singularities, we investigate the analytic structure of these approximants by locating their zeros and poles in the complex $\hat{\mu}_B$ plane.
The pattern of these zeros and poles from our lattice data is shown in~\autoref{fig:RootsPoles}. To assess whether these structures are physical or artifacts due to the limitation of the data, we apply the identical analysis to mock data generated from the analytic HRG model, which possesses a similar statistical error profile to our lattice data. 

As demonstrated in~\autoref{fig:RootsPoles}, the pattern of zeros and poles from the lattice QCD data is statistically indistinguishable from that generated by the analytic HRG mock data. This close resemblance strongly suggests that the poles observed in the Pad\'e approximants are numerical artifacts of the approximation procedure rather than signatures of genuine physical singularities. 
The present Pad\'e analysis therefore does not provide an
unambiguous identification of a Lee--Yang edge singularity
within the sensitivity of the available data. We repeated this analysis using $[4,4]$ and $[5,5]$ Pad\'e approximants and arrived at the same conclusion as discussed in Appendix~\ref{app:uncertainty}. This implies that unless one has access to baryon number susceptibilities beyond fourth order and/or much higher statistical precision, poles of Pad\'e approximants at low temperatures cannot by themselves be taken as evidence for physical singularities.
A similar observation was made in Ref.~\cite{Adam:2025phc}, where Pad\'e poles below $T\approx130$~MeV were found to be consistent with the noisy HRG baseline and therefore excluded from the CEP extrapolation.
The temperatures used in Ref.~\cite{Clarke:2024ugt}, $T\gtrsim120$~MeV, lie above the one studied here.
Still, the present result serves as a warning that the lowest-temperature points in such analyses should be checked against an analytic baseline.

\subsection{QCD thermodynamics at large baryon chemical potential}

\begin{figure}[!htpb]
\centering 
\includegraphics[width=0.34\textwidth]{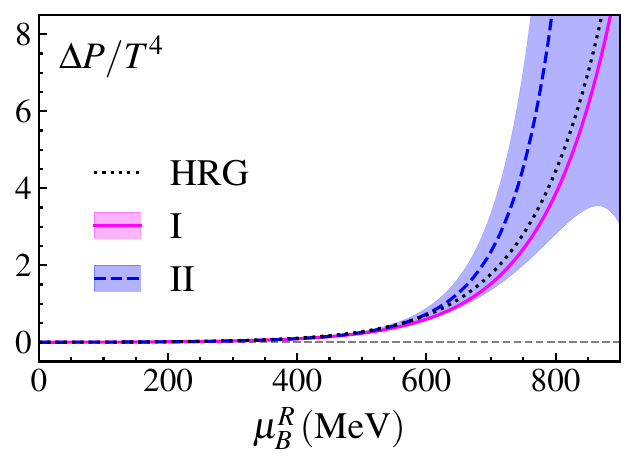} 
\includegraphics[width=0.34\textwidth]{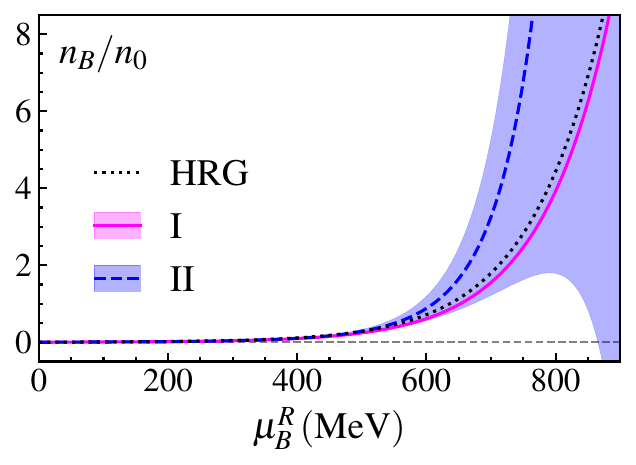}
\includegraphics[width=0.34\textwidth]{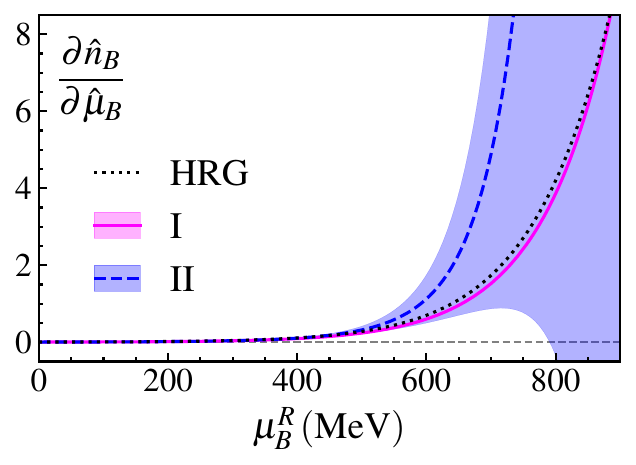}
\caption{Analytic continuation to real baryon chemical potential at $T\approx108$ MeV: pressure difference $\Delta P/T^4$ (top), baryon number density $n_B/n_0$ with $n_0=0.16\,\mathrm{fm}^{-3}$ (middle), and $\partial\hat n_B/\partial\hat\mu_B=\chi_2^B$ (bottom). Magenta solid and blue dashed curves show Ans\"atze I and II, respectively; shaded bands denote central 68.27\% bootstrap intervals about the median curves. The black dotted curves show the HRG prediction.}
\label{fig:realmuB}
\end{figure}

Since the Pad\'e analysis does not resolve any singularity that can be distinguished from numerical
artifacts,
we can ask what constraints the lattice QCD results presented
in this paper provide on QCD thermodynamics at $T=108$ MeV for large values
of $\mu_B$, i.e., we can perform analytic continuation using the two Ans\"atze
to large real $\mu_B$.
The analytic continuation of the two Ans\"atze into the real $\hat{\mu}_B$ region is shown in~\autoref{fig:realmuB}, where we present the pressure difference $\Delta P/T^4$, net baryon number density ${n}_B$ normalized by the normal nuclear matter density $n_0=0.16~\text{fm}^{-3}$, and $\partial \hat{n}_B/\partial\hat{\mu}_B$ as functions of ${\mu}_B$ on the real axis. In this figure we also compare the results of analytic continuation
with HRG predictions.
Perhaps not surprisingly, the $\mu_B$-dependence of pressure, net baryon number density and net baryon number fluctuations for Ansatz I closely follows the HRG 
prediction.
The interacting Ansatz (Ansatz~II) shows no significant deviation from Ansatz I at small chemical potentials (${\mu}_B \lesssim 500$ MeV), indicating that the effects from the interaction parameter $B$ remain minor within this range. Moreover, the interaction parameter $B$ itself, with a median value of $3.8 \cdot 10^{-6}$ and an uncertainty of $4.5 \cdot 10^{-6}$, is statistically consistent with zero. However, at larger chemical potentials (${\mu}_B \gtrsim 500$ MeV), Ansatz~II exhibits a more pronounced increase in $\Delta P$, ${n}_B/n_0$ and $\partial \hat{n}_B/\partial\hat{\mu}_B$, driven by the positive central value of the $B$ parameter, although the uncertainties also grow substantially in this regime. It should be noted that the physical requirements of positive baryon density $n_B  > 0$ and positive susceptibility $\partial \hat{n}_B/\partial\hat{\mu}_B > 0$ restrict the reliable range of our extrapolation. This leads to an upper bound of $\mu_B \lesssim 800$ MeV, which can be directly obtained from the point where the lower edge of the $\partial \hat{n}_B/\partial\hat{\mu}_B$ uncertainty band approaches zero in~\autoref{fig:realmuB}.

\section{Conclusions}

In this paper, we have carried out the first direct lattice QCD study at $T \approx 108$ MeV with (2+1)-flavor HISQ ensembles at nonzero imaginary chemical potential, analyzing baryon number fluctuations up to fourth order. 
Our lattice results on baryon number susceptibilities are analyzed using
non-critical Ans\"atze based on HRG. Within the two-term parametrization,
the fitted coefficient of the second fugacity term is consistent with zero.
We also explored the multi-point Pad\'e approximation method on our lattice data as well
as on the mock data based on HRG. The analysis of both data sets reveals very similar pole structures.
Since the HRG mock data correspond to thermodynamics which is completely analytic, this finding points
to limitations of the multi-point Pad\'e method in identifying the physical singularities at the statistical precision and susceptibility orders
available in the present study. The present analysis therefore does not
provide an unambiguous signal of a critical endpoint at $T\simeq108$~MeV. This finding is qualitatively consistent with the extrapolation analysis of Ref.~\cite{Adam:2025phc}, which, at a single
lattice spacing, assigns an 84\% probability to $\TCEP<103$~MeV or to the absence of a CEP. Our results are also compatible with a CEP below the temperature studied here, as suggested by the hints of criticality near $T=96$~MeV recently reported in Ref.~\cite{Borsanyi:2026mel}.

We also investigated to what
extent our lattice results can constrain QCD thermodynamics at large values
of baryon chemical potential.
Within the fitted hadronic Ans\"atze, we obtained estimates for the pressure
difference, net baryon number density, and baryon number susceptibility at
real chemical potentials up to $\mu_B \simeq 800$~MeV, with uncertainties
increasing substantially at large chemical potential.

As a further check on the lattice results, we compared
$20^3\times10$ and $32^3\times10$ lattices and found mild
volume dependence in the baryon number susceptibilities
at the imaginary chemical potentials examined, in
qualitative agreement with the small finite-size effects
reported at low temperatures~\cite{Borsanyi:2023wno}.
At the lattice spacing used in this study
($N_\tau=10$, $a\approx0.18$~fm), the smaller fitted
normalization $A(T)$ relative to the HRG reference may
partly reflect cutoff effects in the baryon spectrum.
If these effects mainly modify the normalization,
calculations at finer lattice spacings are expected to
refine the quantitative estimates while preserving the
smooth $\mu_B$ dependence of the leading hadronic
contribution.

\section*{Acknowledgements}
We thank Nu Xu and Alexander Adam for interesting discussions. This material is based upon work supported by the U.S.~Department of Energy, Office of Science, Office of Nuclear Physics through Contract No.~DE-SC0012704 and within the frameworks of Scientific Discovery through Advanced Computing (SciDAC) award Fundamental Nuclear Physics at the Exascale and Beyond. This work is supported partly by the National Natural Science Foundation of China under Grant Nos. 12325508, 12293064, and 12293060 as well as the National Key Research and Development Program of China under Contract No. 2022YFA1604900.

This research used awards of computer time provided by the Oak Ridge Leadership Computing Facility, which is a DOE Office of Science User Facility supported under Contract DE-AC05-00OR22725; the National Energy Research Scientific Computing Center, a DOE Office of Science User Facility supported by the Office of Science of the U.S.~Department of Energy under Contract DE-AC02-05CH11231; and the Nuclear Science Computing Center at Central China Normal University ($\mathrm{NSC}^{3}$).

\bibliographystyle{JHEP} 
\bibliography{ref}

\newpage
\begin{widetext}

\appendix

\section{Details of Lattice QCD calculations}
\label{app:lqcd_V}
In this appendix, we present further details of the lattice QCD calculations.
In~\autoref{tab:stat} we list the parameters of lattice QCD simulations at imaginary chemical potentials.
\begin{table}[!hbtp]
\centering
\renewcommand{\arraystretch}{1.2}
\begin{ruledtabular}\begin{tabular}{ccccccc}
    \multirow{2}*{$a\,\operatorname{Im}\mu_{q}$}  
    &   \multicolumn{3}{c}{$20^3 \times 10$}
    &   \multicolumn{3}{c}{$32^3 \times 10$}
    \\
     \cline{2-4} 
     \cline{5-7} 
       & $\Nconf$ & $N_{\rm v1}$ & $N_{\rm v2,3,4}$ & $\Nconf$ & $N_{\rm v1}$ & $N_{\rm v2,3,4}$ \\
    \hline
    $\frac{0 }{23}\frac{\pi}{3N_\tau}$ & 430 084 & 825 & 319& 17 939& 2000 & 500 \\
    $\frac{1 }{23}\frac{\pi}{3N_\tau}$ & 230 688 & 825 & 319& 15 243& 2000 & 500 \\
    $\frac{2 }{23}\frac{\pi}{3N_\tau}$ & 230 678 & 825 & 319& 15 218& 2000 & 500 \\
    $\frac{3 }{23}\frac{\pi}{3N_\tau}$ & 230 678 & 825 & 319& 15 335& 2000 & 500 \\
    $\frac{4 }{23}\frac{\pi}{3N_\tau}$ & 230 678 & 825 & 319& 15 286& 2000 & 500 \\
    $\frac{5 }{23}\frac{\pi}{3N_\tau}$ & 230 678 & 825 & 319& 15 271& 2000 & 500 \\
    $\frac{6 }{23}\frac{\pi}{3N_\tau}$ & 230 592 & 825 & 319& 15 243& 2000 & 500 \\
    $\frac{7 }{23}\frac{\pi}{3N_\tau}$ & 230 399 & 825 & 319 & -- & -- & -- \\
    $\frac{8 }{23}\frac{\pi}{3N_\tau}$ & 230 598 & 825 & 319 & -- & -- & -- \\
    $\frac{9 }{23}\frac{\pi}{3N_\tau}$ & 230 662 & 825 & 319 & -- & -- & -- \\
    $\frac{10}{23}\frac{\pi}{3N_\tau}$ & 230 632 & 825 & 319 & -- & -- & -- \\
    $\frac{11}{23}\frac{\pi}{3N_\tau}$ & 230 664 & 825 & 319 & -- & -- & -- \\
    $\frac{12}{23}\frac{\pi}{3N_\tau}$ & 229 393 & 825 & 319 & -- & -- & -- \\
    $\frac{13}{23}\frac{\pi}{3N_\tau}$ & 228 831 & 825 & 319 & -- & -- & -- \\
    $\frac{14}{23}\frac{\pi}{3N_\tau}$ & 229 456 & 825 & 319 & -- & -- & -- \\
    $\frac{15}{23}\frac{\pi}{3N_\tau}$ & 230 610 & 825 & 319 & -- & -- & -- \\
    $\frac{16}{23}\frac{\pi}{3N_\tau}$ & 230 658 & 825 & 319 & -- & -- & -- \\
    $\frac{17}{23}\frac{\pi}{3N_\tau}$ & 230 666 & 825 & 319 & -- & -- & -- \\
    $\frac{18}{23}\frac{\pi}{3N_\tau}$ & 230 659 & 825 & 319 & -- & -- & -- \\
    $\frac{19}{23}\frac{\pi}{3N_\tau}$ & 230 658 & 825 & 319 & -- & -- & -- \\
    $\frac{20}{23}\frac{\pi}{3N_\tau}$ & 229 999 & 825 & 319 & -- & -- & -- \\
    $\frac{21}{23}\frac{\pi}{3N_\tau}$ & 229 272 & 825 & 319 & -- & -- & -- \\
    $\frac{22}{23}\frac{\pi}{3N_\tau}$ & 228 928 & 825 & 319 & -- & -- & -- \\
    $             \frac{\pi}{3N_\tau}$ & 228 267 & 825 & 319 & -- & -- & -- \\
\end{tabular}\end{ruledtabular}
\caption{Simulation parameters and statistics on $20^3 \times 10$ and $32^3 \times 10$ lattices with the physical light-to-strange quark mass ratio $m_l/m_s=1/27$ and strange quark mass $am_s=0.0829$, at a temperature of $T =107.71~\mathrm{MeV}$. The gauge coupling was fixed at $\beta=6.245$. In this table, $N_{\rm v1}$ represents the number of random noise vectors used to calculate $D_1=\partial \ln \det M_f/\partial \mu_f$, where $M_f$ is the staggered fermion matrix for quark flavor $f$ and $\mu_f$ is the corresponding flavor chemical potential. $N_{\rm v2,3,4}$ is the number of random noise vectors used in calculating $n$th-order operators ($n \in \{2, 3, 4\}$), $D_n=\partial^n \ln \det M_f/\partial \mu_f^n$. $\Nconf$ denotes the number of configurations for this lattice ensemble.}
\label{tab:stat}
\end{table}
\begin{figure}[!htpb]
\centering
\includegraphics[width=0.45\textwidth]{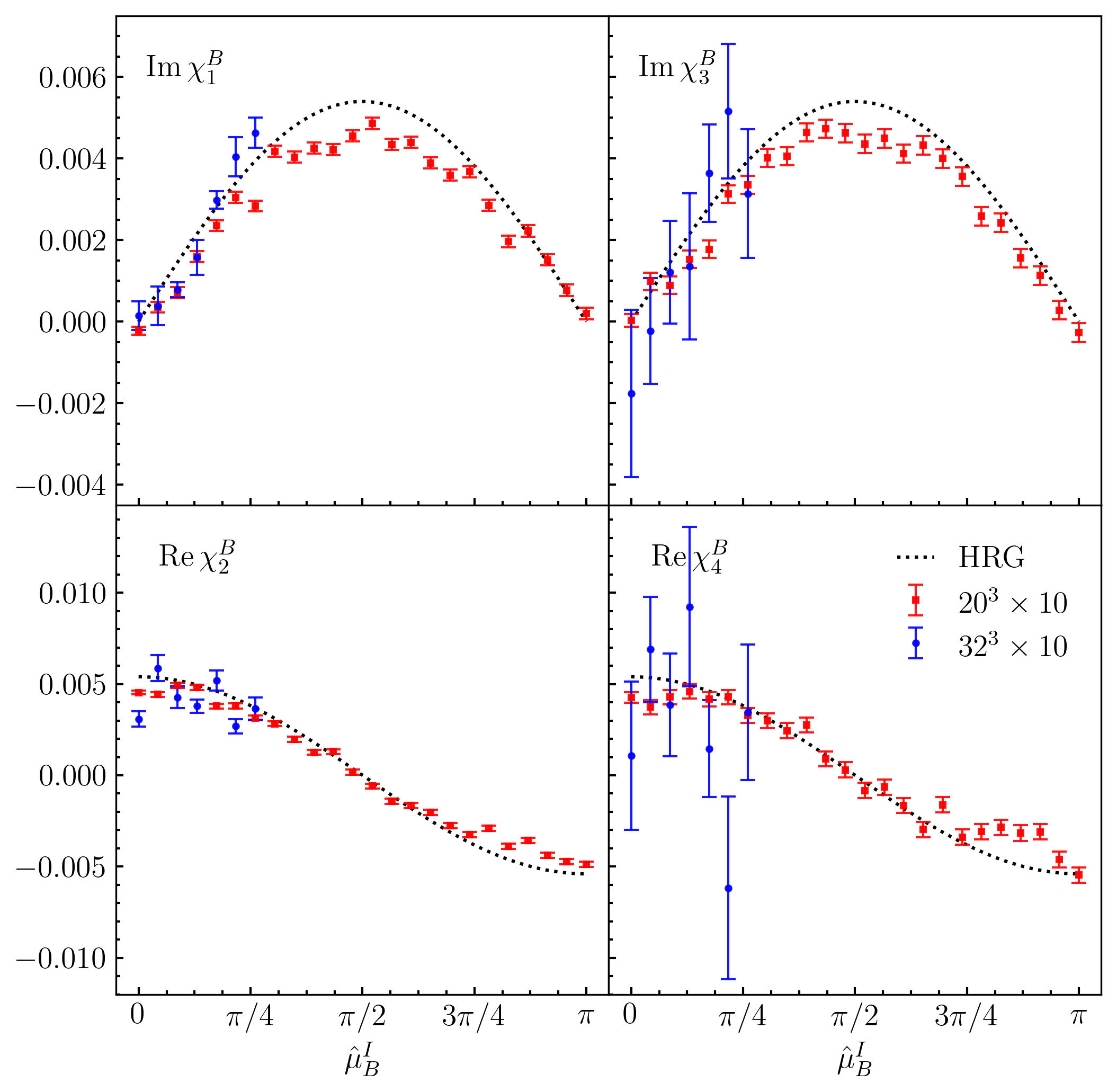}
\includegraphics[width=0.48\textwidth]{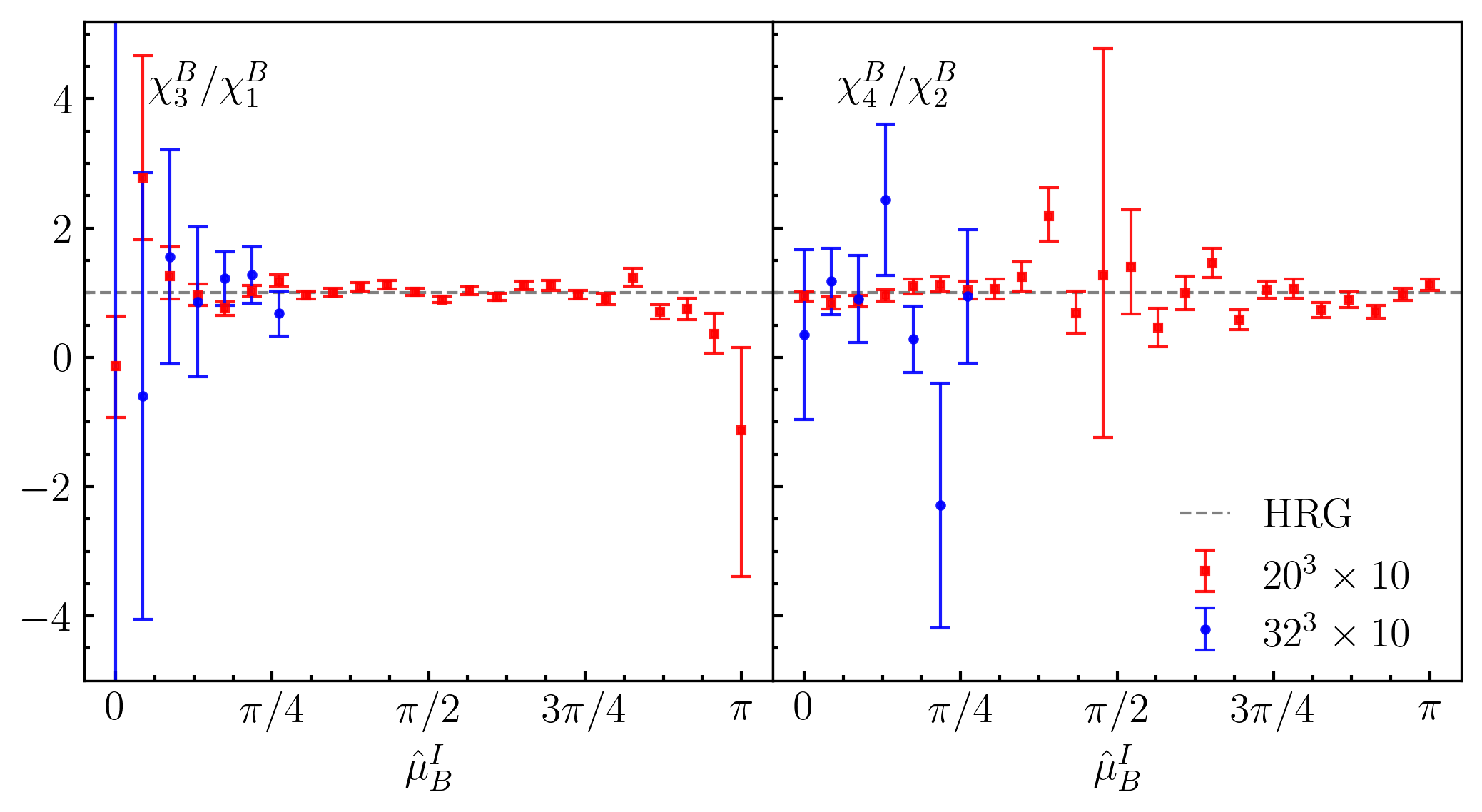}
\caption{Volume dependence of $\chi_1^B$, $\chi_2^B$, $\chi_3^B$, and $\chi_4^B$ (left), as well as the ratios $\chi_3^B/\chi_1^B$ and $\chi_4^B/\chi_2^B$ (right).}
\label{fig:Vdep}%
\end{figure}

In~\autoref{fig:Vdep}, we have also examined the volume dependence of our results by comparing susceptibilities calculated on $20^3 \times 10$ and $32^3 \times 10$ lattices. We find that this volume dependence is mild and does not affect our conclusions.  This observation aligns with recent findings from the Wuppertal--Budapest collaboration, which reported similarly small finite-volume effects in simulations at temperatures $T \gtrsim 135\,\mathrm{MeV}$, particularly highlighting mild effects for temperatures $T \lesssim 145\,\mathrm{MeV}$ at their lowest aspect ratio of 2~\cite{Borsanyi:2023wno}.

\section{Fits to lattice QCD data and systematic uncertainties}
\label{app:uncertainty}

We analyze data at 24 discrete values of the imaginary chemical potential, labeled by the index $i$ ($i = 1, \ldots, 24$). At each point $\hat{\mu}_{B,i}$, we begin with a set of $N_{\text{conf}, i}$ configurations.

To properly account for the correlations among the susceptibilities $\chi_1^B$–$\chi_4^B$ at each individual point $\hat{\mu}_{B,i}$ and to estimate the uncertainty on their values, we employ a bootstrap procedure. For each $\hat{\mu}_{B,i}$, we generate $N_{\text{boot}}$ bootstrap samples. Each sample is created by randomly drawing $N_{\text{conf}, i}$ configurations with replacement from the original set of configurations at that specific $\hat{\mu}_{B,i}$. For each bootstrap sample, we compute the mean values of $\chi_1^B$–$\chi_4^B$. This process yields $N_{\text{boot}}$ estimates for each susceptibility at each chemical potential. From this distribution of bootstrap values, we take the median as our best estimate for the true mean value of each $\chi_n^B$ at $\hat{\mu}_{B,i}$.

The covariance matrix $\Sigma_i$ describes the uncertainties and correlations of the susceptibility estimates $\chi_1^B$--$\chi_4^B$ at the $i\nth$ chemical potential. These matrices are kept fixed across the bootstrap fits.

We jointly fit each bootstrap sample using $\Sigma_i$. The linear Ans\"atze I and II are fitted by generalized least squares, with 95 and 94 degrees of freedom for the 24-point fits. The reported $\chi^2$ contains only data residuals; AICc is $\chi^2+2k+2k(k+1)/(N-k-1)$ for $N$ data values and $k$ parameters. Central curves are pointwise bootstrap medians. Table entries give medians and central 68.27\% confidence intervals, with asymmetric uncertainties shown explicitly where needed. Shaded bands show the same percentile intervals.

\begin{table}[!htp]
\centering
\renewcommand{\arraystretch}{1.4} \begin{tabular}{l|cccc|cccc}
 & \multicolumn{4}{c|}{\textbf{Lattice QCD Data}} & \multicolumn{4}{c}{\textbf{HRG Mock Data}} \\ 
 & \multicolumn{2}{c}{\textbf{All 24 points}} & \multicolumn{2}{c|}{\textbf{Random 12 points}} & \multicolumn{2}{c}{\textbf{All 24 points}} & \multicolumn{2}{c}{\textbf{Random 12 points}} \\ 
 & \textbf{Ansatz I} & \textbf{Ansatz II} & \textbf{Ansatz I} & \textbf{Ansatz II} & \textbf{Ansatz I} & \textbf{Ansatz II} & \textbf{Ansatz I} & \textbf{Ansatz II} \\ \hline
\textbf{Parameters} & & & & & & & & \\
\quad $A$ ($\times 10^{-3}$) & 4.584(25) & 4.582(25) & 4.584(62) & 4.584(63) & 5.397(30) & 5.397(30) & 5.397(42) & 5.397(43) \\ 
\quad $B$ ($\times 10^{-5}$) & -- & 0.38(45) & -- & 0.4(10) & -- & -0.01(51) & -- & -0.01(72) \\ 
\textbf{Statistics} & & & & & & & & \\
\quad $\chidof$ & $4.20_{-0.38}^{+0.40}$ & $4.22_{-0.38}^{+0.40}$ & $4.17_{-0.69}^{+0.75}$ & $4.20_{-0.70}^{+0.75}$ & $0.99_{-0.14}^{+0.15}$ & $0.99_{-0.14}^{+0.15}$ & $0.99_{-0.19}^{+0.22}$ & $0.99_{-0.19}^{+0.22}$ \\ 
\quad AICc & $401_{-36}^{+38}$ & $401_{-36}^{+38}$ & $198_{-32}^{+35}$ & $198_{-32}^{+35}$ & $96_{-13}^{+14}$ & $97_{-13}^{+14}$ & $48_{-9}^{+10}$ & $50_{-9}^{+10}$ \\ \hline
\end{tabular}
\caption{Parameters and fit statistics for Ans\"atze I and II applied to lattice QCD and HRG mock $\chi_1^B$--$\chi_4^B$ data, using all 24 chemical potentials or random subsets of 12 points. For each data set, the random-subset analysis uses 300000 bootstrap samples. In each sample, 12 of the 24 chemical potentials are selected uniformly without replacement. Within each data set, Ans\"atze I and II and all three Pad\'e orders use the same bootstrap realization and selected points for the joint fits to $\chi_1^B$--$\chi_4^B$. 
Uncertainties represent central 68.27\% confidence intervals; nearly symmetric uncertainties are given in parentheses.}
\label{tab:fit_parameters}
\end{table}

\begin{table}[!htp]
\small
\centering
\renewcommand{\arraystretch}{1.4} \begin{tabular}{l|l|cc|cc|cc}
\multicolumn{2}{c|}{} & \multicolumn{2}{c|}{Padé [3,3]} & \multicolumn{2}{c|}{Padé [4,4]} & \multicolumn{2}{c}{Padé [5,5]} \\
\cline{3-8} %
\multicolumn{2}{c|}{} & All 24 & Random & All 24 & Random & All 24 & Random \\
\multicolumn{2}{c|}{} & points & 12 points & points & 12 points & points & 12 points \\
\hline
\multirow{2}{*}{$\chidof$} & lattice & $4.00_{-0.38}^{+0.40}$ & $4.05_{-0.70}^{+0.77}$ & $4.06_{-0.39}^{+0.41}$ & $4.09_{-0.73}^{+0.80}$ & $4.03_{-0.39}^{+0.42}$ & $4.10_{-0.75}^{+0.83}$ \\ 
& HRG mock & $0.97_{-0.14}^{+0.15}$ & $0.95_{-0.20}^{+0.23}$ & $0.97_{-0.14}^{+0.15}$ & $0.94_{-0.20}^{+0.23}$ & $0.96_{-0.14}^{+0.16}$ & $0.92_{-0.20}^{+0.24}$ \\ 
\hline %
\multirow{2}{*}{AICc} & lattice & $373_{-34}^{+36}$ & $184_{-30}^{+32}$ & $375_{-34}^{+36}$ & $183_{-29}^{+32}$ & $370_{-34}^{+36}$ & $182_{-29}^{+31}$ \\ 
& HRG mock & $101_{-13}^{+14}$ & $54.0_{-8.3}^{+9.6}$ & $103_{-12}^{+14}$ & $57.4_{-8.0}^{+9.3}$ & $105_{-12}^{+13}$ & $61.1_{-7.7}^{+9.0}$ \\ 
\hline
\end{tabular}
\caption{Similar to~\autoref{tab:fit_parameters} but for fit results for $\chi_1^B$--$\chi_4^B$ obtained using multi-point Pad\'e approximants (\autoref{eq:pade_ansatz}) of orders [3,3], [4,4] and [5,5].}
\label{tab:fit_parameters_pade}
\end{table}

In~\autoref{tab:fit_parameters} we list the fit parameters together with the values of AICc and $\chidof$ for fits of Ans\"atze I and II to $\chi_{1}^B$, $\chi_{2}^B$, $\chi_{3}^B$ and $\chi_{4}^B$ at imaginary baryon chemical potential on $20^3\times 10$ lattices. For comparison, we also show in~\autoref{tab:fit_parameters_pade} the values of AICc and $\chidof$ from multi-point Padé fits of orders [3,3], [4,4] and [5,5]. In both tables, we also show the results obtained using the fits to a reduced subset of the dataset.

In~\autoref{fig:zeros_poles_order4-5} we show the patterns of zeros and poles for baryon number density [panels (a,b)] and pressure [panels (c,d)] obtained from fits using the multi-point Pad\'e approximants of orders [4,4] [panels (a,c)] and [5,5] [panels (b,d)]. Results from lattice QCD data and the HRG mock data resemble each other as is the case shown in~\autoref{fig:RootsPoles}.

\begin{figure}[!htp]
\centering
\includegraphics[width=0.35\textwidth]{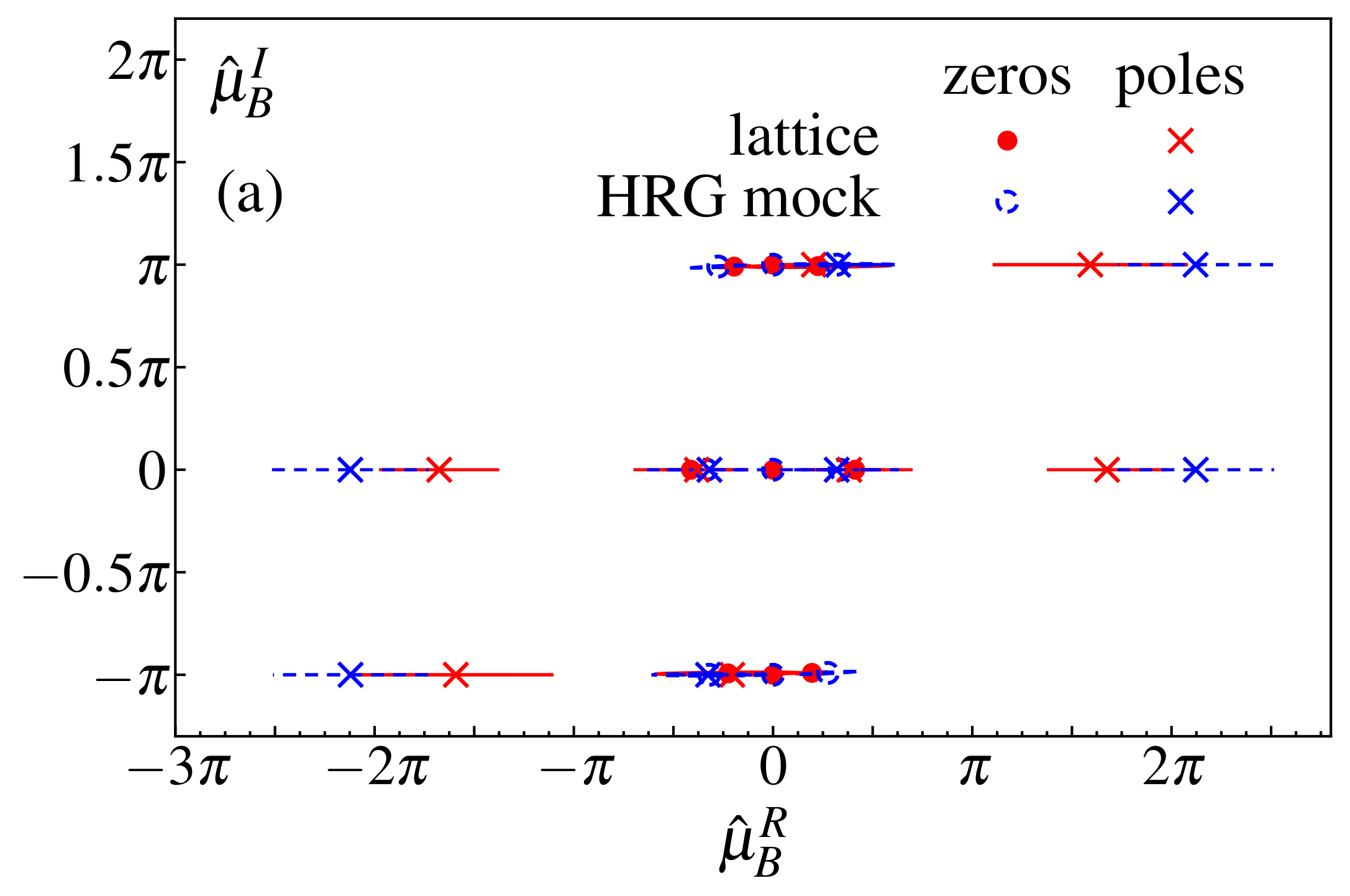}
\includegraphics[width=0.35\textwidth]{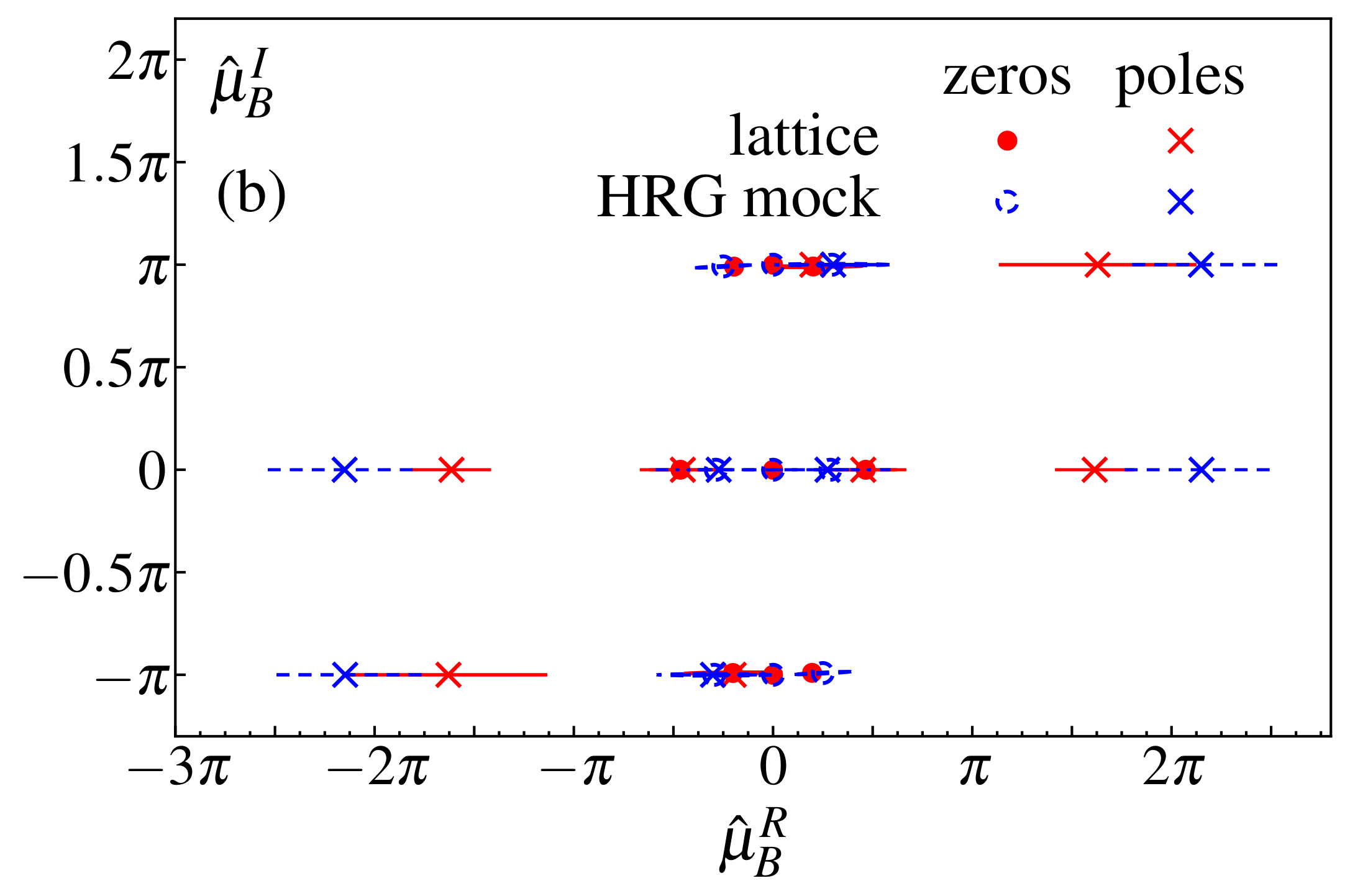} \\
\includegraphics[width=0.35\textwidth]{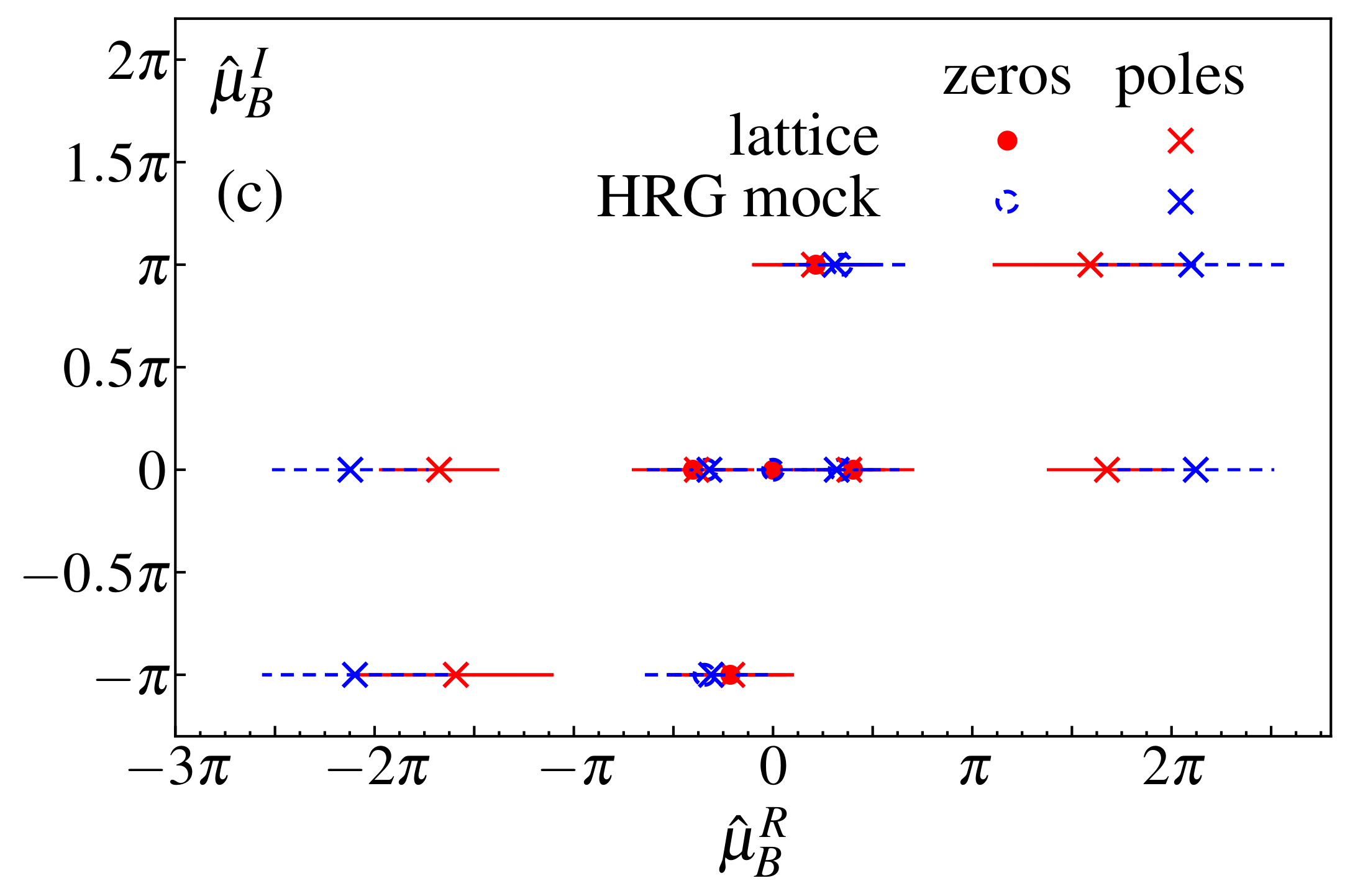}
\includegraphics[width=0.35\textwidth]{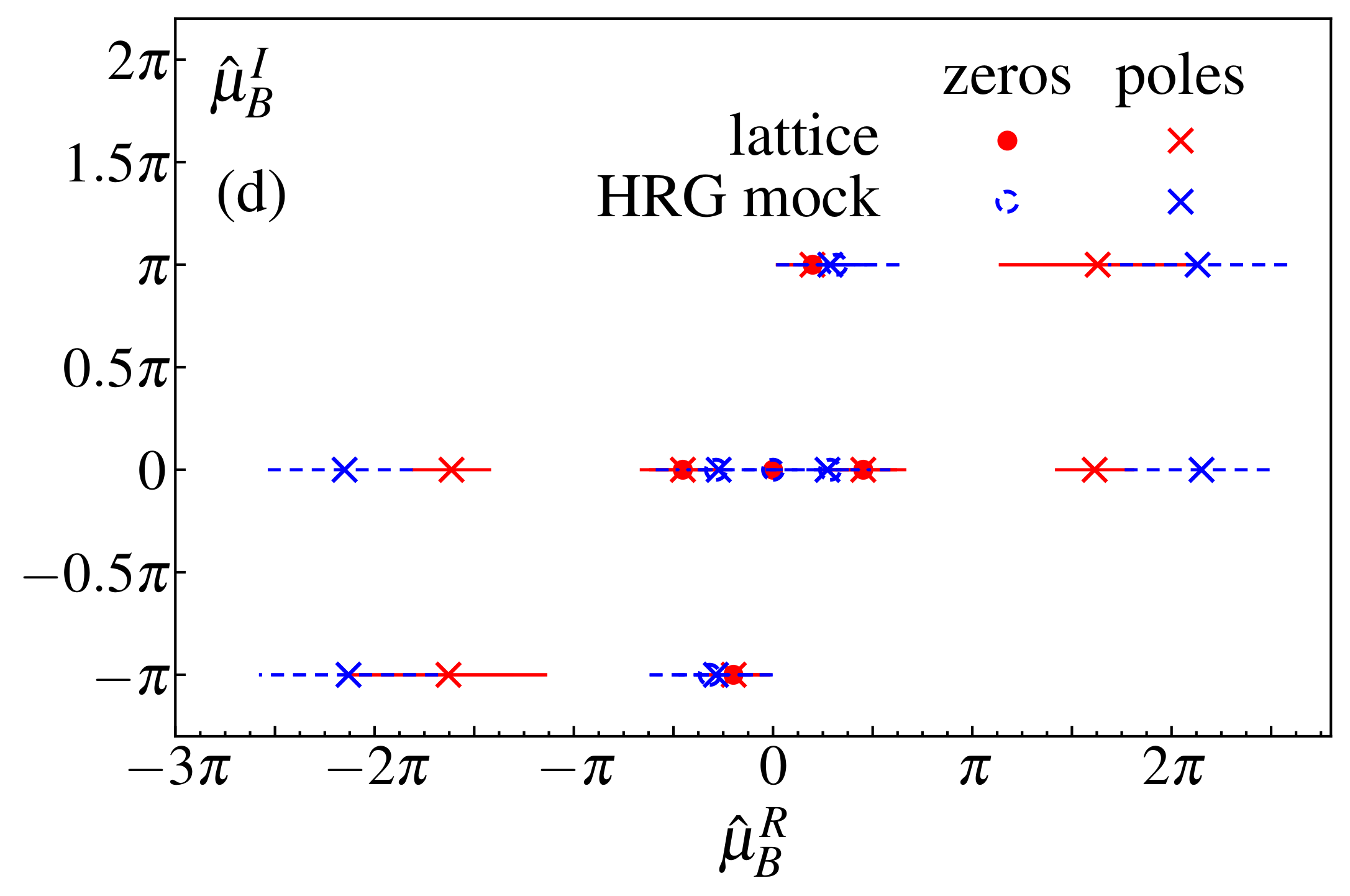} 
\caption{Zeros and poles in the complex plane for the baryon number density in panels (a,b) and pressure in panels (c,d), obtained from multi-point Pad\'e fits to lattice data and HRG mock data. Panels (a,c) show the [4,4] approximants, and panels (b,d) show the [5,5] approximants.} 
\label{fig:zeros_poles_order4-5}
\end{figure}

\end{widetext}

\end{document}